\documentclass[aps,prl,twocolumn,10pt,amsmath,amssymb,superscriptaddress,floatfix]{revtex4-2}
\usepackage[T1]{fontenc}
\usepackage{textcomp}
\usepackage{graphicx}
\usepackage{bm}
\usepackage{color}
\usepackage{relsize}
\usepackage{braket}
\usepackage{bbold}
\usepackage{txfonts}
\usepackage{epstopdf}
\usepackage{hyperref}

\begin{document}

\title{Structural Control of Altermagnetic Wave Symmetry in Two-Dimensional Perovskites}
\author{Ke Ji}
\affiliation{COMMIT, Department of Physics, University of Antwerp, Groenenborgerlaan 171, B-2020 Antwerp, Belgium}
\author{Yu Xie}
\affiliation{School of Materials Science and Physics, China University of Mining and Technology, Xuzhou 221116, China}
\author{Xiaofan Shen}
\affiliation{COMMIT, Department of Physics, University of Antwerp, Groenenborgerlaan 171, B-2020 Antwerp, Belgium}
\affiliation{School of Materials Science and Physics, China University of Mining and Technology, Xuzhou 221116, China}
\author{Junting Zhang}
\affiliation{School of Materials Science and Physics, China University of Mining and Technology, Xuzhou 221116, China}
\author{Milorad V. Milo\v{s}evi\'c}
\email{milorad.milosevic@uantwerpen.be}
\affiliation{COMMIT, Department of Physics, University of Antwerp, Groenenborgerlaan 171, B-2020 Antwerp, Belgium}
\date{\today}

\begin{abstract}

Altermagnetism combines compensated magnetization with momentum-dependent spin splitting. We here establish a symmetry rule for monolayer perovskites - octahedral rotation supports g-wave altermagnetism, while coupling rotation to a tilt can produce d-wave order. \textit{Ab initio} calculations validate this rule in candidate oxide and fluoride compounds and predict strain-driven phase transitions. We show that biaxial strain switches Ca$_2$MnO$_4$ between g- and d-wave states, while larger tensile strain favors stripe antiferromagnetic and ferromagnetic order. For the multilayer stacking and magnetic configurations studied, we derive the conditions under which altermagnetic splitting persists. Together, these results establish lattice-distortion symmetry as a design principle for controlling altermagnetic spin splitting in two-dimensional materials. 
\end{abstract}

\maketitle

Altermagnetism (AM) has emerged as a fundamental third class of magnetism, distinct from conventional ferromagnetism (FM) and antiferromagnetism (AFM). Despite exhibiting fully compensated magnetization in real space, altermagnets are uniquely characterized by non-relativistic spin splitting in momentum space. This phenomenon allows them to merge the primary advantages of both FM and AFM systems, offering large spin polarization alongside intrinsic immunity to external magnetic perturbations. Crucially, unlike the weak spin splitting in conventional AFM materials that relies on relativistic spin-orbit coupling, the spin splitting in altermagnets is independent of spin-orbit coupling and can reach energetic scales comparable to the exchange splitting in ferromagnets~\cite{mejkal2022,Mazin2022,Smejkal2022,Bai2024}. Consequently, AM hosts a rich spectrum of exotic physical phenomena, including the anomalous Hall effect, crystal valley Hall effect, giant magnetoresistance, and nontrivial superconductivity, which hold immense potential for next-generation spintronics~\cite{Song2025,Smejka2022,Zhu2023,GonzalezBetancourt2023,Han2024}.

Currently, expanding the range of material candidates for altermagnets remains a primary challenge. Fundamentally, AM requires opposite-spin sublattices to be related by appropriate crystal rotation or mirror operations, while inversion or translation operations connecting these sublattices must be absent~\cite{Jiang2024,Chen2024,Chen2025}. Compared with bulk materials, two-dimensional (2D) monolayers are highly promising candidates because their prevalent Néel antiferromagnetic order is conducive to inducing AM, and their reduced dimensionality allows for easier modulation via external fields. While AM has been observed in several monolayer materials, current research predominantly focuses on van der Waals systems, where the realization of AM is severely constrained by specific electronic instabilities and rigid lattice symmetries~\cite{Zh2023,Milivojevi2024,Che2025,Zhang2025,Parfenov2025}. Identifying a universal, structurally driven mechanism to bypass these lattice constraints remains a critical hurdle.

Perovskites, characterized by the general formula $\mathrm{ABX_3}$, provide a versatile platform for designing AM owing to their diverse structural distortions, which modify the symmetry relations between opposite-spin sublattices~\cite{Woodward1997,Carpenter2009,2016}. Distortion-induced AM has already been demonstrated in bulk perovskites and Ruddlesden–Popper phases, involving octahedral rotation, antiferroelectric distortion, and Jahn–Teller distortion~\cite{Naka2025,Bernardini2025,Cui2026,Zhang2026,mm8t-82q4,Liu2026,Duan2025}. Whether distortion-induced AM persists down to the monolayer limit remains an open question. Furthermore, a comprehensive understanding of how individual lattice distortion modes and their combinations govern the emergence and wave symmetry of AM in perovskites remains to be established. 

In this work, through systematic symmetry analysis, we demonstrate that cooperative octahedral rotation selectively breaks the symmetry operations enforcing spin degeneracy (spatial inversion and translation) while preserving those required for AM. Coupling to other lattice distortions can preserve AM while modifying its wave symmetry. Using first-principles calculations, we validated the emergence of altermagnetic spin splitting driven by these distortions across a series of perovskite monolayers. Furthermore, owing to the strong spin-lattice coupling inherent to perovskite structures, we reveal that strain engineering provides a deterministic pathway to modulate these magnetic states. Applied strain can effectively switch the system between d-wave and g-wave AM, and even drive a reversible phase transition between spin-degenerate antiferromagnetic and altermagnetic states. Moreover, we establish the stacking and magnetic-order conditions for AM in 2D multilayer perovskites. All odd-layer systems support spontaneous AM, whereas some even-layer systems require specific combinations of magnetic order and octahedral rotation. However, when spontaneous AM is absent, it can be induced by an out-of-plane electric field $E_z$.

\begin{figure}[htb]
\centering
\includegraphics[width=\linewidth]{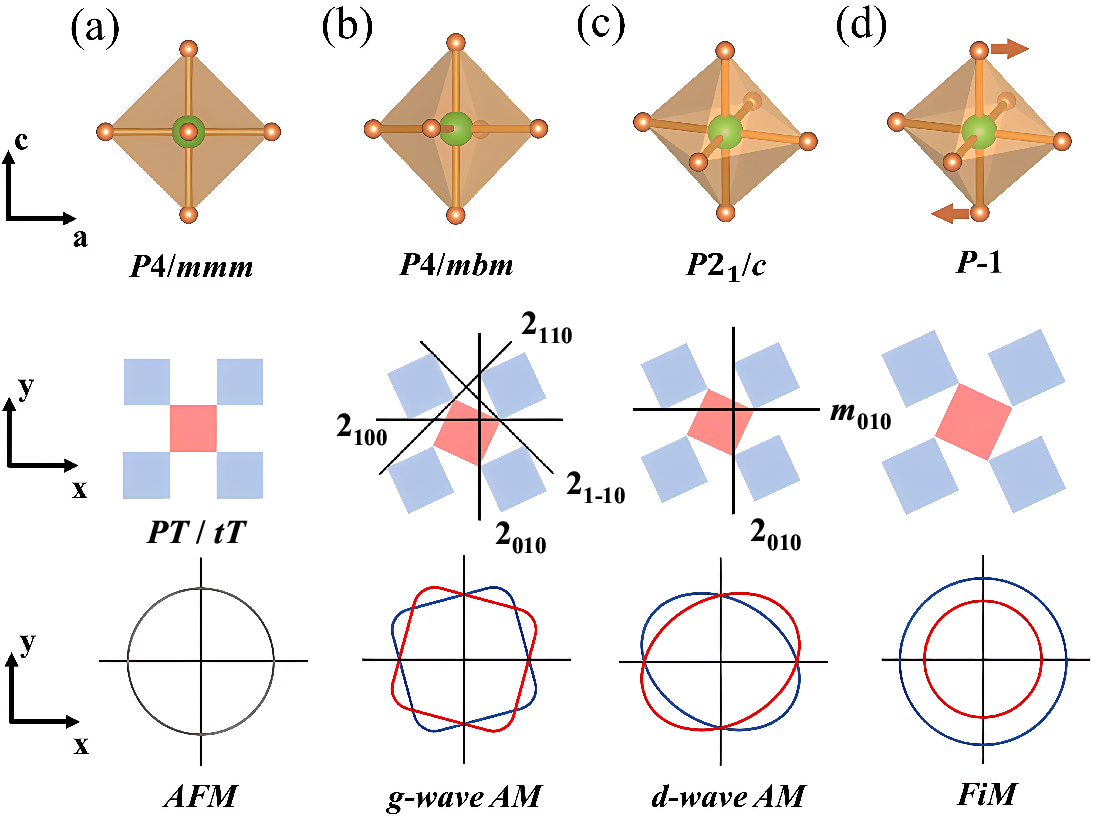}
\caption{Four structural phases of perovskite monolayer with different lattice distortion modes and their corresponding spin-splitting. (a) Prototype phase. (b) Single rotation mode. (c) Rotation mode combined with tilt mode. (d) Rotation mode combined with tilt and antipolar mode. AM, AFM and FiM represent altermagnetism, antiferromagnetism and ferrimagnetism, respectively.}
\label{fig1}
\end{figure}

Considering that perovskites may undergo structural reconstruction when reduced to the monolayer limit, we start from the prototype phase (space group $P4/mmm$) and consider all possible lattice distortion modes, as shown in Fig.~S1 of the Supplementary Material. In perovskites, octahedral rotation is the most common lattice distortion mode, originating from the ion radius mismatch. In monolayers, it presents as rotation or tilt, corresponding to irreducible representations $M_{2}^{+}$ and $M_{5}^{+}$, with the rotation axes along the out-of-plane and in-plane directions, respectively. However, other lattice distortion modes often exist in systems containing specific ions. For example, the Jahn–Teller mode is typically present in systems $d^4$ or $d^9$ (such as $\mathrm{Cr^{2+}}$ and $\mathrm{Cu^{2+}}$), corresponding to an irreducible representation $M_{3}^{+}$\cite{Halperin1971}. Furthermore, lattice distortion modes associated with ferroelectricity typically exist in systems containing $d^0$ configuration or lone-pair electrons (such as $\mathrm{Ti^{4+}}$ and $\mathrm{Bi^{3+}}$)~\cite{Cohen1992,Wang2003,Zhang2006}.
In monolayer perovskites, these modes include polar mode, antipolar mode, and antiferroelectric mode, corresponding to irreducible representations $\mathit{\Gamma}_{5}^{-}$, $\mathit{\Gamma}_{5}^{+}$ and $M_{5}^{-}$, respectively. 

We analyze the space group and spin space group (with Néel antiferromagnetic order) of the structural phases constructed by each lattice distortion mode in Table~S1 of the Supplementary Material. Apart from rotation mode and Jahn-Teller mode, for the remaining distortion modes, two different order parameters $(a, 0)$ and $(a, a)$ were considered, corresponding to the octahedral rotation axis or ion displacement along [100] and [110] directions, respectively. In the prototype phase, the parity-time (PT) and translation-time ($t$T) symmetry preserves spin degeneracy, as shown in Fig.~\ref{fig1}(a). The introduction of rotation mode can break spin degeneracy and leads to AM, as shown in Fig.~\ref{fig1}(b). In the $P4/mbm$ phase, four two-fold screw axis operations relate the two antiferromagnetic sublattices, leading to g-wave AM. Although the Jahn-Teller mode can also induce AM, in 2D monolayers, the resulting staggered orbital order usually induces ferromagnetic order\cite{Ji2023}. The structural phases constructed by other lattice distortion modes all maintain spin degeneracy. Notably, in 2D collinear magnets without spin–orbit coupling, $2_{001}$ or $m_{001}$ operations, including those accompanied by fractional translations, also enforce spin degeneracy when they exchange opposite-spin sublattices, such as the $Pmna$ phase constructed from single tilt mode.

We further consider structural phases containing two modes in Table~S2 of the Supplementary Material. Our analysis shows that combinations of rotation with other arbitrary modes can still maintain AM, but the inclusion of additional modes further breaks the symmetry and consequently leads to d-wave AM, as shown in Fig.~\ref{fig1}(c). In the $P2_1/c$ phase constructed by rotation and tilt modes, the two antiferromagnetic sublattices are only associated with slide mirror $m_{010}$ and two-fold screw axis $2_{010}$, resulting in d-wave AM. For combinations of the tilt mode with other distortion modes (without rotation mode), we consider three cases in which the tilt axis is parallel, perpendicular, or at a 45° angle to the direction of the ion displacement. Only the combination of tilt mode and antipolar mode can break spin degeneracy. Due to the absence of symmetry operations relating the two antiferromagnetic sublattices, complete spin splitting emerges in the other phases, except for the $P2_1/c$ phase ($M_{5}^{+}(a,0) \oplus \mathit{\Gamma}_{5}^{+}(b,-b)$). The $P2_1/c$ phase is similar to $M_{2}^{+} \oplus M_{5}^{+}(a,0)$ phase, it also relates two sublattices through the operations of $m_{010}$ and $2_{010}$. 

Finally, combining three different modes, the presence of the rotation mode ensures that all structural phases break spin degeneracy, as shown in Table S3 of the Supplementary Material. In certain low-symmetry structural phases, no symmetry operation connects the two sublattices, resulting in a complete spin splitting. Such as the \textit{P}-1 phase ($M_{2}^{+} \oplus M_{5}^{+}(a,0) \oplus \mathit{\Gamma}_{5}^{+}(b,0)$), as shown in Fig.~\ref{fig1}(d).

Following this theoretical analysis, we examine further the selected perovskite monolayers. In order to identify possible distortion modes, we first calculated the phonon spectra of the prototype phases, as shown in Fig.~S2 of the Supplementary Material. For perovskite monolayers $\mathrm{Ca_2MnO_4}$, $\mathrm{Sr_2TcO_4}$, and $\mathrm{K_2MnF_4}$, two unstable vibrational modes (i.e., soft modes) appear at the high symmetry M point in the Brillouin zone, which belong to the rotation and tilt modes, and the lowest-frequency mode is the rotation mode. Furthermore, an unstable vibrational mode appears at the high-symmetry X point, characterized by a tilt-like distortion in which neighboring octahedra rotate in the same direction along one direction and in opposite directions along the other. For $\mathrm{La_2CrO_4}$, the results are similar, as two unstable vibrational modes appear at the high symmetry M point in the Brillouin zone. However, no unstable vibration mode appears at the high symmetry X point and the lowest-frequency mode is the tilt mode. For monolayer $\mathrm{Sr_2MnO_4}$, only one unstable vibrational mode appears at the high symmetry M point which belongs to the rotation mode. For monolayer $\mathrm{Ba_2MnO_4}$, in the phonon spectrum, there is no soft mode. In contrast, the unstable vibrational modes in $\mathrm{Y_2CrO_4}$ are more complex, including an antipolar mode at the $\Gamma$ point and an antiferroelectric mode at the M point. These results indicate that the perovskite monolayers exhibit rich distortion behaviors, which can play a crucial role in modulating their altermagnetic properties.

\begin{figure}[t]
\centering
\includegraphics[width=\linewidth]{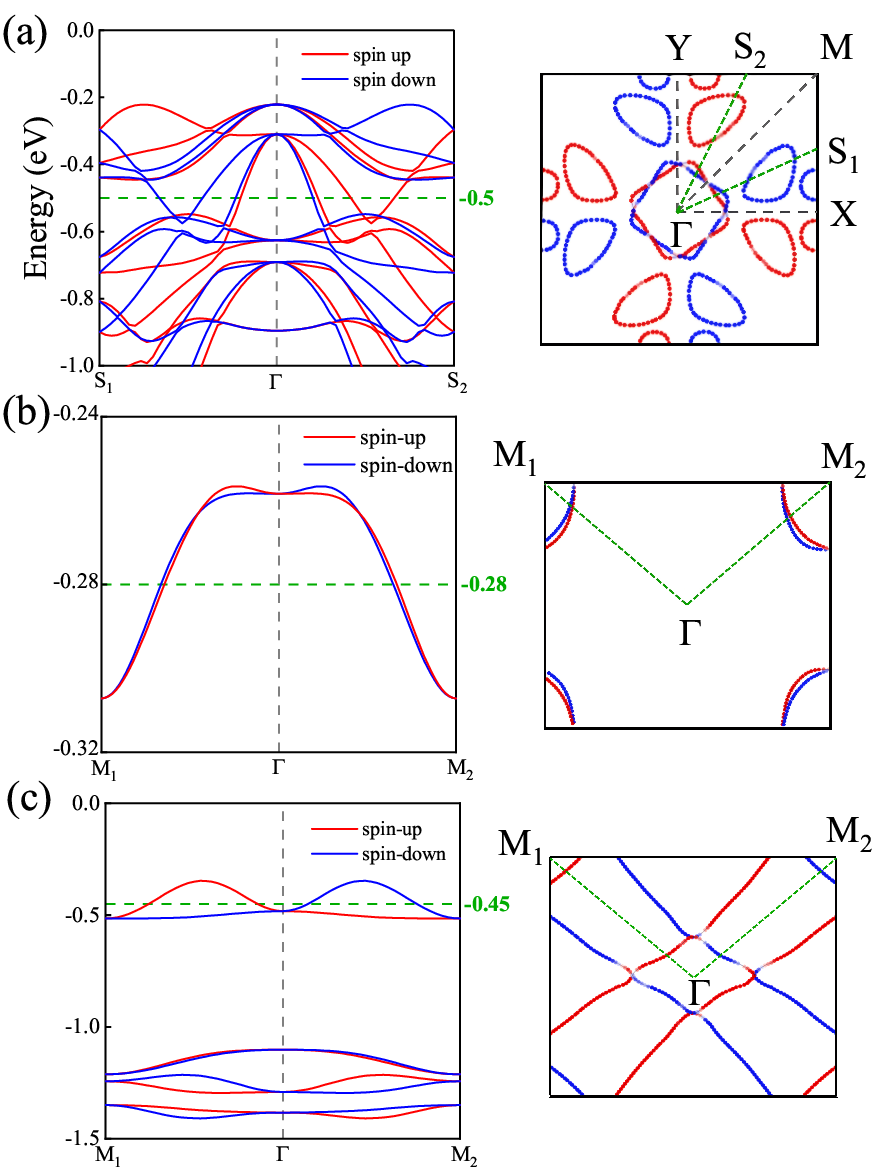}
\caption{Band structure and Fermi surface of the ground-state phases of monolayer (a) $\mathrm{Ca_2MnO_4}$, (b) $\mathrm{La_2CrO_4}$ and (c) $\mathrm{Y_2CrO_4}$. }
\label{fig2}
\end{figure}

To determine their ground-state structure, we considered all these soft modes and their combinations to construct structural phases, and then calculated their energy by optimizing the atomic coordinates and the in-plane lattice constants under fixed structural symmetry. As shown in Table~S4 of the Supplementary Material, for perovskite monolayers $\mathrm{Ca_2MnO_4}$, $\mathrm{Sr_2TcO_4}$, and $\mathrm{K_2MnF_4}$, the ground-state phase exhibits only a single rotation mode ($P4/mbm$). Since the unstable vibrational modes appear at the high symmetry X point, the tilt modes can exist alone but cannot coexist with rotation mode. For monolayer $\mathrm{Sr_2MnO_4}$, only the rotation mode is stable, corresponding to its ground-state phase. For monolayer $\mathrm{Ba_2MnO_4}$, all the distortion modes are unstable, and the ground-state phase is the prototype one. For monolayer $\mathrm{La_2CrO_4}$, all structural phases are found stable and the ground-state structure contains both rotation and tilt modes ($M_{2}^{+} \oplus M_{5}^{+}(a,0)$). As shown in Table~S5 of the Supplementary Material, for monolayer $\mathrm{Y_2CrO_4}$, all structural phases composed of a single mode are stable, except for the antiferroelectric mode. Since the introduction of the antipolar mode ($\Gamma_{5}^{+}(b,-b)$) does not change the crystal symmetry, the ground-state phase ($P2_1/c$) can be generated from any pair-combination of rotation, tilt, or antipolar modes. 

In 2D perovskite monolayers, the octahedral crystal field ($O_h$ symmetry) transforms into the tetragonal crystal field ($D_{4h}$ symmetry), which causes the double-degenerate $e_g$ orbitals to split into a lower-energy $d_{x^2-y^2}$ orbital and a higher-energy $d_{3z^2-r^2}$ orbital, while the triple-degenerate $t_{2g}$ orbitals split into the single $d_{xy}$ orbital and the double-degenerate $d_{xz}/d_{yz}$ orbitals. For typical high-spin $d^3$ or $d^5$ systems, the Goodenough--Kanamori--Anderson rules predict that a $180^\circ$ super-exchange interaction favors the Néel antiferromagnetic order. To verify this, we considered the ferromagnetic order and three different antiferromagnetic orders for the ground-state phase of each material and calculated their relative energies. In all these perovskite monolayers, the ground-state phases exhibit robust Néel antiferromagnetic order, as shown in Table~S6 of the Supplementary Material. 

\begin{figure*}[t]
\centering
\includegraphics[width=0.8\linewidth]{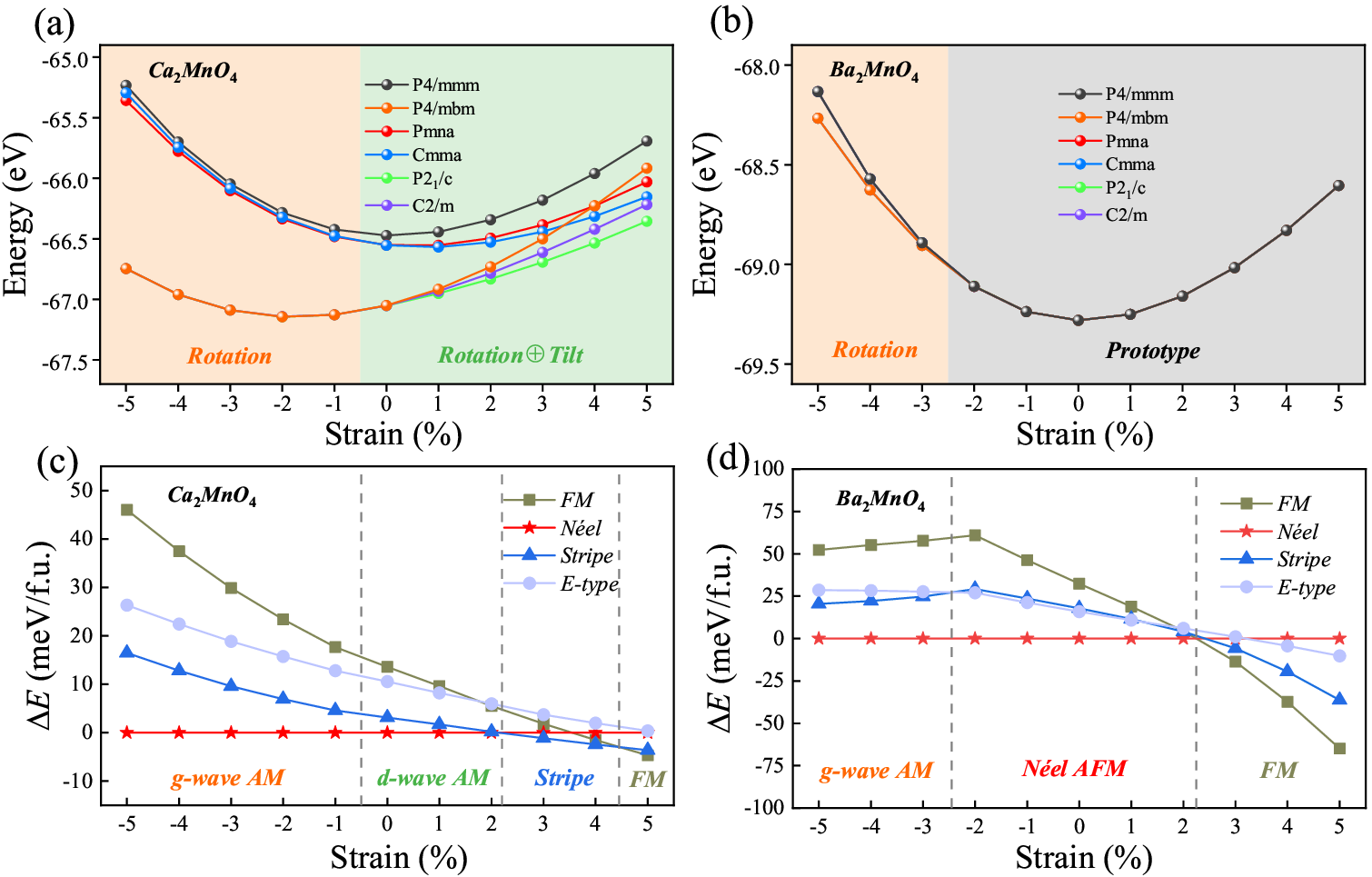}
\caption{ Variation of energy with biaxial strain for different structural phases of perovskite monolayers (a) $\mathrm{Ca_2MnO_4}$ and (b) $\mathrm{Ba_2MnO_4}$. Structural optimization was performed for all phases, while some overlapping curves indicate that the corresponding structural phases are unstable and transform into other phases upon optimization. The colored shaded regions indicate the ground-state phases at the corresponding strain levels. Energy differences between the other magnetic configurations and the Néel configuration of the ground-state phases at different biaxial strains for (c) $\mathrm{Ca_2MnO_4}$ and (d) $\mathrm{Ba_2MnO_4}$. }
\label{fig3}
\end{figure*}

In order to explore the electronic properties and altermagnetic behavior of 2D perovskites, we next calculated the spin-polarized band structures and Fermi surface of their ground-state phases. Consistent with the previous analysis, all the band structures exhibit spin splitting. For monolayer $\mathrm{Ca_2MnO_4}$, the two antiferromagnetic sublattices are related by multiple symmetry operations, namely four two-fold screw axis operations. Therefore, it exhibits g-wave AM characteristics, with spin splitting appearing along the $\Gamma$–S path, while spin degeneracy is preserved along the $\Gamma$–X–M–$\Gamma$ path, as shown in Fig.~\ref{fig2}(a). For monolayer $\mathrm{La_2CrO_4}$, although the introduction of the tilt mode disrupts the symmetry, the $m_{010}$ and $2_{010}$ operations between the two antiferromagnetic sublattices are still preserved. As shown in Fig.~\ref{fig2}(b), it exhibits d-wave AM, with spin splitting appearing along the $\Gamma$–M path while spin degeneracy is preserved along the X–$\Gamma$–Y path. For monolayer $\mathrm{Y_2CrO_4}$, the introduction of the antipolar mode ($\Gamma_{5}^{+}(b,-b)$) does not further break the symmetry. As shown in Fig.~\ref{fig2}(c), it also exhibits d-wave behavior. The spin-splitting behavior of the other three materials is consistent with that of $\mathrm{Ca_2MnO_4}$, as shown in Fig.~S5 of the Supplementary Material.

Since octahedral rotation distortions originate from ionic size mismatches, perovskite structures are highly sensitive to strain. Under compressive strain, perovskite structures generally favor rotation mode, whereas tensile strain typically promotes the tilt mode, although the specific response may vary depending on the material composition and initial structural distortions. Consequently, structural distortions can be effectively tuned by strain engineering, enabling efficient manipulation of AM. We thus examined the effect of biaxial strain on the structural and magnetic properties of perovskite monolayers $\mathrm{Ca_2MnO_4}$ and $\mathrm{Ba_2MnO_4}$. As shown in Fig.~\ref{fig3}(a), under compressive strain, the ground-state structures of $\mathrm{Ca_2MnO_4}$ consistently exhibit a single rotation mode. In contrast, under tensile strain, the ground-state structures transform into phases that feature a combination of rotation and tilt modes. At zero strain, the ground-state phase is also the $P2_1/c$ phase, which differs from the ground-state phase obtained by full optimization under strain-free conditions. This difference arises because the zero-strain state is defined using the lattice constants of the fully optimized prototype phase. As shown in Fig.~\ref{fig3}(c), the antiferromagnetic ground state of Néel remains stable in the strain range of -5\% to 2\%, allowing strain-induced control of different symmetries of altermagnetic waves. However, at 3\% tensile strain, the magnetic ground state changes to Stripe-type AFM (PT symmetry protects spin degeneracy), and at 5\% strain it further evolves into FM state. This behavior is likely associated with the weakening of the nearest-neighbor superexchange interaction under tensile strain. The ground-state phase of monolayer $\mathrm{Ba_2MnO_4}$ corresponds to the prototype phase in the broad range of strains (cf. Fig.~\ref{fig3}(b)). Under larger compressive strain (<-2\%), the ground-state phase transforms into a rotation-dominated phase, enabling the transition from the common AFM to the g-wave AM state (cf. Fig.~\ref{fig3}(d)). Under higher tensile deformation (>2\%), it transforms directly into the ferromagnetic ground state. Their phonon dispersions prove their dynamical stability under maximum strain, as shown in Fig.~S6 of the Supplementary Material.

\begin{figure}[b]
\centering
\includegraphics[width=\linewidth]{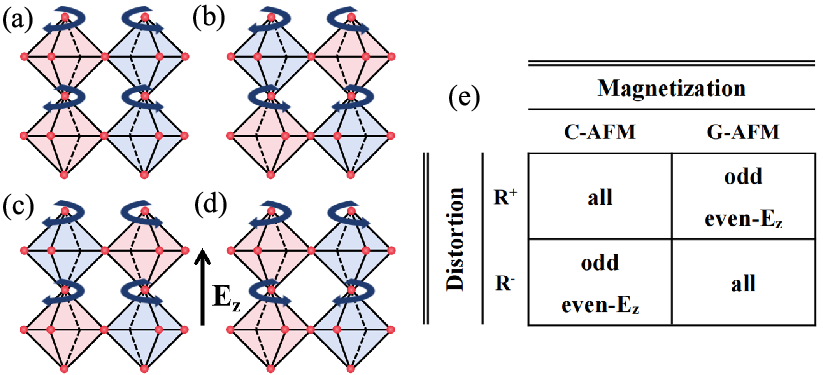}
\caption{Four magnetic and octahedral rotation configurations in perovskite bilayers: (a) $R^{+}$ with C-AFM, (b) $R^{-}$ with G-AFM, (c) $R^{+}$ with G-AFM, (d) $R^{-}$ with C-AFM. Here, $R^{+}$ and $R^{-}$ denote out-of-plane nearest-neighbor octahedra rotating in the same and opposite directions, respectively. $E_z$ denotes the applied out-of-plane electric field. (e) Emergence of altermagnetism in 2D perovskite materials with different number of layers. }
\label{fig4}
\end{figure}

Altermagnetism induced by octahedral rotation distortions and Néel antiferromagnetic order can be further generalized to 2D perovskites with an arbitrary number of layers. However, in multilayer structures, its emergence depends critically on a specific combination of octahedral rotation stacking and magnetic order along the z-axis. Taking bilayer as an example, we first consider the case where the octahedra rotate in the same direction ($R^{+}$). For the C-type antiferromagnetic (C-AFM) order, as shown in Fig.~\ref{fig4}(a), the system still exhibits AM. However, for the G-type antiferromagnetic (G-AFM) order shown in Fig.~\ref{fig4}(c), although spin splitting is allowed within each individual layer, the bilayer remains spin degenerate because the opposite spin sublattices are related by the horizontal mirror $m_{001}$ and spatial inversion $P$. In contrast, reverse octahedral rotation stacking ($R^{-}$) exhibits the opposite behavior: the G-AFM.order can induce AM, while the C-AFM order corresponds to conventional AFM. Although the systems shown in Fig.~\ref{fig4}(c) and (d) do not exhibit spontaneous AM, it can be induced by a vertical electric field ($E_z$) that breaks the $P$ and $m_{001}$ symmetries. Thus, as summarized in Fig.~\ref{fig4}(e), for the stacking patterns and magnetic orders considered here, spontaneous AM persists in odd-layer systems, whereas in even-layer systems it occurs only for the combinations of $R^{+}$ with C-AFM or $R^{-}$ with G-AFM. For the remaining even-layer configurations, AM can be induced by an out-of-plane electric field $E_z$.

In conclusion, our results place lattice degrees of freedom at the center of altermagnetic control in two-dimensional perovskites. Rather than acting only as a mechanism for lifting spin degeneracy, structural distortions determine the symmetry class of the resulting altermagnetic state. The particularly rich distortion landscape of perovskites therefore provides a setting in which distinct forms of momentum-dependent spin splitting can emerge within the same structural family. This perspective shifts the focus from identifying individual altermagnetic compounds toward understanding how structural symmetry can be used to navigate between different magnetic states.

The strong sensitivity of these states to strain and layer stacking further suggests that altermagnetism in two-dimensional perovskites need not be regarded as a fixed material property, but rather as a tunable collective state controlled by structural boundary conditions. In particular, the interplay between lattice distortions and magnetic stacking provides an additional degree of freedom beyond the monolayer limit, opening a route toward thickness- and stacking-dependent control of altermagnetic order. More broadly, the symmetry-based picture developed here should be useful for identifying other low-dimensional perovskites in which structural distortions can be exploited to manipulate nonrelativistic spin splitting. Experimental control through epitaxial strain, interface engineering, and layer-number selection could provide natural routes for testing these predictions and for realizing switchable altermagnetic states in oxide heterostructures.

This work was supported by the Research Foundation-Flanders (FWO). K.J. acknowledges support by China Scholarship Council (No. 202406420012). The computational resources and services were provided by the VSC (Flemish Supercomputer Center), funded by the FWO and the Flemish Government -- department EWI.

\bibliographystyle{apsrev4-2}
\bibliography{refs}
\end{document}